\pdfoutput=1
\documentclass{article}
\usepackage{arxiv}
\usepackage{etoolbox}
\renewcommand{\headeright}{}
\makeatletter
\patchcmd{\@maketitle}{\textsc{\undertitle}\\}{}{}{\PackageError{main}{The title block was not patched}{}}
\makeatother
\usepackage[T1]{fontenc}
\usepackage[utf8]{inputenc}
\usepackage{mathptmx}
\usepackage{microtype}
\usepackage{amsmath,amssymb}
\usepackage{graphicx}
\usepackage{booktabs,makecell,adjustbox}
\newsavebox{\tablebox}
\usepackage{xcolor}
\usepackage{enumitem}
\usepackage[font=small,labelfont=bf,skip=6pt]{caption}
\usepackage{placeins}
\usepackage[title]{appendix}
\usepackage{listings}
\usepackage[super,comma,sort&compress]{natbib}
\usepackage[colorlinks=true,allcolors=blue!45!black]{hyperref}

\setlist{itemsep=2pt,topsep=4pt}

\makeatletter\renewcommand{\@biblabel}[1]{#1}\makeatother
\title{Toward autonomous curation of large-scale thermoelectric plot data}
\author{\parbox{\dimexpr\textwidth-12pt\relax}{\centering Yifan Sun$^{1}$, Zhi Li$^{2}$, Heyang Chen$^{2}$, Yang Liu$^{1}$, Sunisth Kumar$^{3}$, Ken Kurosaki$^{1}$ and Chris Wolverton$^{2}$\\[6pt]
  {\normalfont\small $^{1}$Kyoto University, Japan\\[1pt]
  $^{2}$Northwestern University, USA\\[1pt]
  $^{3}$The University of Tokyo, Japan}}}
\date{}

\begin{document}
\maketitle

\begin{abstract}
Reliable machine learning and data-driven discovery of thermoelectric materials need large amounts of experimental data. In thermoelectrics, much of this data is locked in plots in papers, and digitizing them by hand is prone to error and cannot keep pace with the growing literature. Here we show for the first time, using 50 literature-style figures redrawn from real experimental data, that language models can extract thermoelectric plot data with high accuracy. Closed models are more accurate than open models when queried directly, but the gap largely disappears when the models are equipped with basic coding capabilities to read and measure the images. The best closed and open models accurately extract more than 98\% of the symbols with few made-up values, and their performance carries over to six original, unpublished figures. To keep autonomous extraction checkable, we also propose the PixTrace provenance protocol, in which the agent records where in the image each value was read, together with the locations of supporting evidence. On the test figures, keeping this additional provenance record does not negatively impact the agent's extraction accuracy. Together, these results show that accurate, checkable and affordable plot extraction at large scale is possible today. Linked to the corresponding sample information in the text of each paper, the extracted plot data provides a key missing piece of a comprehensive experimental thermoelectric database that can accelerate the design of thermoelectric materials.

\end{abstract}

\FloatBarrier
\section{Introduction}\label{sec:1}

Thermoelectric materials convert heat directly into electricity without moving parts, which makes them attractive for recovering waste heat. Their performance is judged by the dimensionless figure of merit $zT$, which rises with the magnitude of the Seebeck coefficient and the electrical conductivity and falls with the thermal conductivity. Finding materials with a higher $zT$ is hard, because it means searching a vast space of host compounds, dopants and processing routes. In recent years, materials informatics has sped up this search: models trained on large sets of experimental data predict $zT$ and other properties of new compounds, such as the Seebeck coefficient and the thermal conductivity, screen candidates for synthesis and reveal design rules.\cite{Parse2024,Jia2024,Sun2026,Li2022,Barua2025a,Barua2024,Barua2025b,Barua2026} Most of this data exists only as plots, because each thermoelectric property is measured as a function of temperature and reported as a curve.

These models draw mainly on Starrydata,\cite{Katsura2025a,Katsura2019} the largest public collection of such data\cite{Athar2025} and the main source for machine learning in the field.\cite{Parse2024,Jia2024,Barua2025a,Barua2024,Barua2025b,Barua2026} Its curators open each paper, find the figures and trace every curve with a semi-automatic web tool, and by January 2025 they had collected about 148,000 curves from about 9,000 thermoelectric papers.\cite{Katsura2025a} However, machine-learning models are now limited by the amount, quality and diversity of the available data,\cite{Athar2025,Athar2026} and extracting more by hand is difficult to scale: tracing figures, especially those with many overlapping symbols, is slow and prone to error. Consequently, reading all of these figures by hand is not realistic while the literature grows by thousands of papers per year, and an autonomous way to read them would unlock the full value of the experimental data in the literature for data-driven analysis and modeling. The thermoelectric field is not new to automated data extraction. For example, ChemDataExtractor, an information extraction tool for the chemical literature, produced the first automatically generated thermoelectric database from the text of 60,843 papers.\cite{Sierepeklis2022} Since then, language models have been shown to extract accurate materials data from text,\cite{Polak2024,Dagdelen2024} and for thermoelectrics they have been used to extract property values from text and tables.\cite{Itani2025,Ghosh2026} Plots are naturally the next step.

Unlike text, a plot does not state its values, which have to be read from the positions of the symbols against the axes. Outside of thermoelectrics, multimodal language models have been tested on this task\cite{Polak2025,Turan2026,Zhang2026} and used, often together with image processing, to collect data at scale, for example plots of phase-change materials,\cite{Cha2026} diffraction patterns of covalent organic frameworks\cite{Gao2026} and creep curves.\cite{Wu2026a} A model can read a plot in two ways. The first is by eye. PlotExtract,\cite{Polak2025} a fixed chain of prompts in which the model reads the points, plots them again and compares the two plots, found points on published plots with about 92\% precision and a mean error of about 3\% of the data range. In long answers, however, models can lose track of the image and write points where a plot is empty.\cite{Goel2026} The second is to measure the image with code, which can increase the accuracy of answers to questions about numerical quantities in materials figures.\cite{Hu2026} WebPlotDigitizer (automeris.io), widely used to digitize plots by hand, now also offers a skill with which a coding agent does the digitizing. To our knowledge, none of these works is aimed at thermoelectric figures, which have their own plotting style, with several samples in one panel and many overlapping symbols. Whether today’s models can read such figures accurately enough to automate the curation of high-quality training data for materials informatics, and which models and settings work best, is therefore still underexplored.

Accuracy alone is not enough, however. Extraction at large scale also needs provenance, a record of where each value comes from, to satisfy the FAIR principles\cite{Wilkinson2016} and allow doubtful values to be identified later. For charts and scientific documents, recent methods mark the bars, points or page regions that support the answer to a question.\cite{Goswami2025,Suri2025,Wei2026} Data extraction is fundamentally different, because every value needs its own record. WebPlotDigitizer, for example, saves the axis calibration and the pixel of every point. In thermoelectric figures, where symbols often overlap, the record should also show which visible part of the symbol supports each value, to shed light on how the model arrived at it. However, because recording provenance is additional work, whether a model can keep such a record without losing accuracy is a second open question.

In this work, we address both questions and show for the first time that language models can extract thermoelectric plot data accurately. As a benchmark, we redrew 50 published thermoelectric figures from their Starrydata values in the style of the original panels, so that the figures look real and the exact position of every symbol is known. We then tested nine closed and open models in two ways: by eye from a single API request, with and without the written extraction rules of an expert, and as coding agents that can view the image and measure it with their own Python code, without dedicated digitizing software. Every extracted value is scored against the exact truth of every symbol, for accuracy and for made-up values. Four of the models are also tested on six original, unpublished figures.

We find that what matters most is whether a model measures the image. From a single request, only the closed models read most symbols correctly, but as coding agents the open models nearly close the gap, with few made-up values. For the second question, we propose PixTrace, a provenance protocol for plot extraction, in which the agent records how it calibrated each axis and where on the image each value was read. More importantly, it also keeps track of the visible pixels that support the extraction, so that the reliability of every extracted value can be assessed. With this additional task, the agents stay about as accurate, and most of them almost stop making up values. Our results highlight that even laboratories that run small open models on their own hardware can already extract thermoelectric plot data with high accuracy and with a record behind every value. Autonomous extraction of plot data at large scale, with provenance, is thus within reach. It can open the experimental data now locked in plots to machine learning and materials informatics in thermoelectrics, and help researchers find promising materials faster.

\FloatBarrier
\section{Methods}\label{sec:2}

\enlargethispage{\baselineskip}
\subsection{Benchmark construction}\label{sec:2.1}

\begin{figure}[htbp]
\centering
\phantomsection\label{fig:1}
\includegraphics[width=1\textwidth]{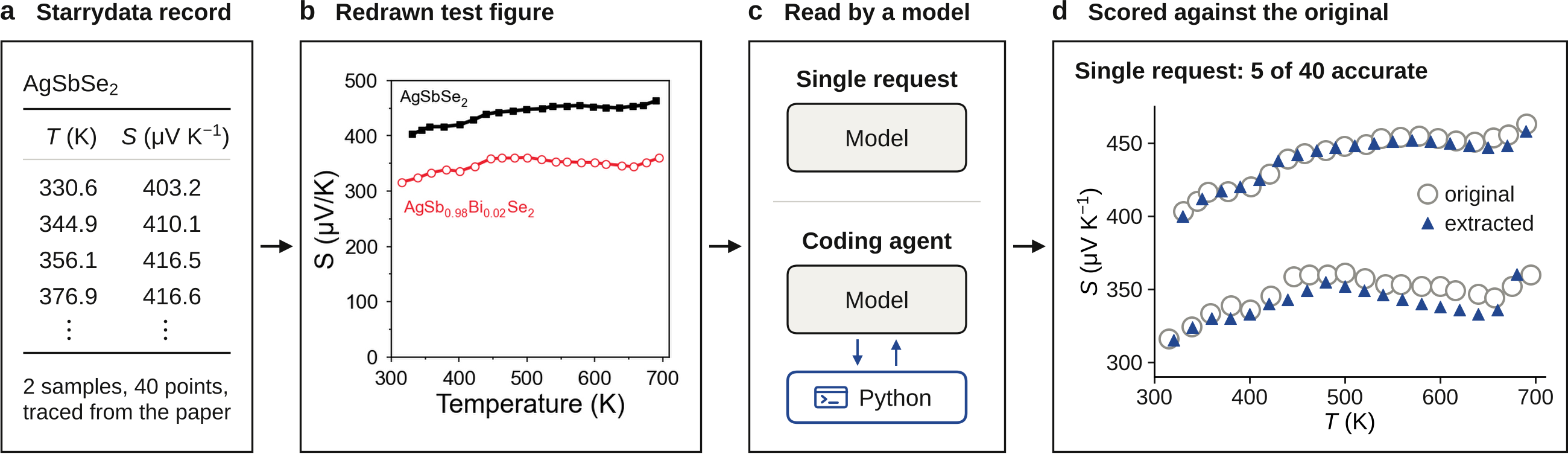}
\caption*{\textbf{Figure~1.} How the test works, shown on a selected test figure. (a) The values of a published figure, as stored in Starrydata. (b) The figure redrawn from these values in the style of the published panel. Because we draw it ourselves, the true center of every symbol is known. (c) The figure is given to a model. From a single request the model answers once; as a coding agent it first views the image and can then run Python code on it. (d) Example of the values that a model extracted from a single request (triangles), drawn on the original values (circles): 5 of the 40 symbols are accurate within 1\% of the axis length. As a coding agent, the same model read all 40 accurately.}
\end{figure}

To judge whether a model reads a figure correctly, the true value of every symbol must be known, including symbols that are partly hidden by others. Published figures do not give this directly, so we redrew figures from the values that Starrydata curators traced from them (Figure~\hyperref[fig:1]{1}a,b). We selected 50 records at random from Starrydata and drew each figure in the style of its published panel, with the same axis ranges and ticks, symbols, colors, legend and fonts. Because we drew the figures ourselves, the value, the position and the visible share of every symbol are known. The 50 test figures hold 212 curves and 3,099 symbols (examples in Figure~A1); Appendix~A gives the sampling and the drawing details.

\subsection{Models and testing}\label{sec:2.2}

\paragraph{Models.} We test nine models (Table~\hyperref[tab:1]{1}): three tiers of one family (Claude Haiku, Sonnet and Opus 5.5), to see how performance changes with the tier, the mid-tier models of two other companies (GPT-6.2 Sol and Gemini 4 Neon), and four models with openly released weights. The two smaller open models can run on a single workstation.

\begin{table}[htbp]
\centering
\phantomsection\label{tab:1}
\caption*{\textbf{Table~1.} Details of the nine models selected for testing. The closed models run at the medium reasoning setting of their provider. The open models run at high (three of the four offer no medium setting). No temperature is set for any model. All models except Claude are run through OpenRouter. Exact model versions, prices and limits are in Appendix C.}
\vspace{3pt}
\small\setlength{\tabcolsep}{5pt}
\begin{adjustbox}{max width=\textwidth}
\begin{tabular}{@{}lllll@{}}
\toprule
Group & Model & Developer & Parameters & Effort \\
\midrule
Closed & Claude Haiku 5.5 & Anthropic & not published & medium \\
 & Claude Sonnet 5.5 & Anthropic & not published & medium \\
 & Claude Opus 5.5 & Anthropic & not published & medium \\
 & GPT-6.2 Sol & OpenAI & not published & medium \\
 & Gemini 4 Neon & Google & not published & medium \\
\addlinespace
Large open & DeepSeek V4.1 Flash & DeepSeek & 552 billion & high \\
 & GLM-5.3 Flash & Z.ai & 320 billion & high \\
\addlinespace
Small open & Qwen4 35B & Alibaba & 35 billion & high \\
 & Inkling 2 Mini & Thinking Machines & 26 billion & high \\
\bottomrule
\end{tabular}
\end{adjustbox}
\end{table}

\paragraph{Experiment setup.} During testing, every model gets the same image and the same task: extract every symbol of every curve as a pair of values, with the curve name from the legend (Appendix~B). To see how expert prompting and tool use affect the extraction, we compare three methods:

\begin{itemize}
  \item \textbf{A single request.} The model sees the image and writes the values in one reply, by eye. This is how most people use a chat model.
  \item \textbf{A single request with expert-guided rules.} The same single request with added rules that describe how a careful human curator reads a plot (Appendix~B.2).
  \item \textbf{A coding agent.} The model works on a computer with Python and may take as many steps as it needs with no further guidance or step-by-step instructions. It has six basic tools: to view the image, list, read and write files, run Python code and finish (Appendix~B.3). In all experiments with coding agents, a run is stopped after US\$5 or 60 minutes, as a safety net against runs that do not end (Appendix~C).
\end{itemize}

\subsection{Scoring}\label{sec:2.3}

\begin{figure}[htbp]
\centering
\phantomsection\label{fig:2}
\includegraphics[width=1\textwidth]{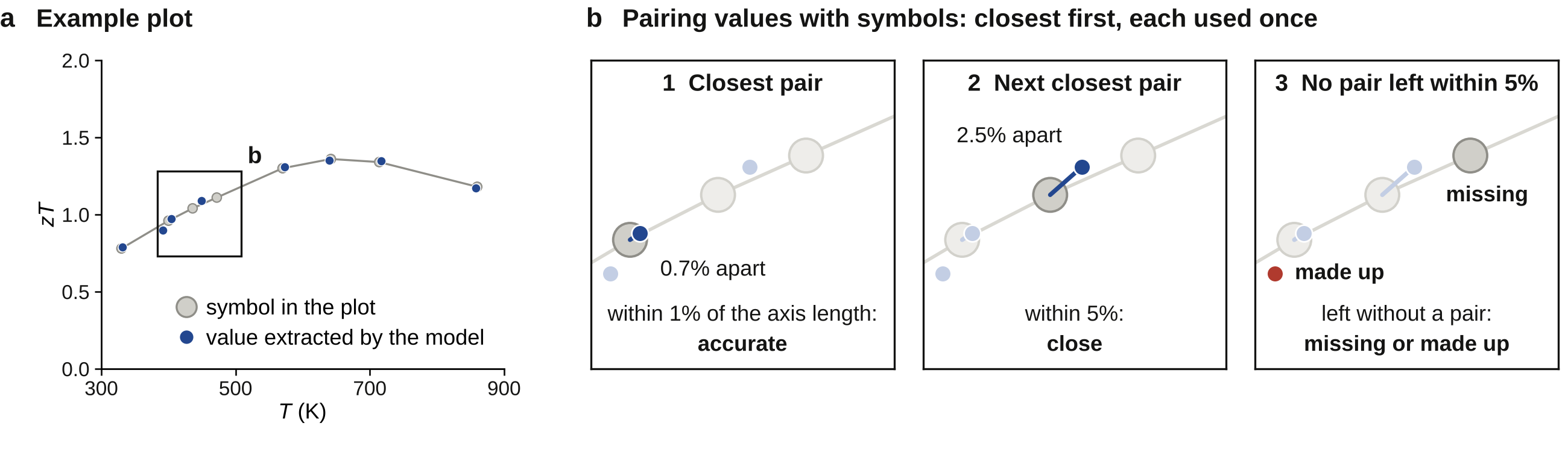}
\caption*{\textbf{Figure~2.} How an answer is scored, shown on an example plot. (a) A plot with eight symbols and the values extracted from it (dots). (b) The boxed part enlarged, in steps: the closest value and symbol are paired first, then the closest of those still free, until no more pairs can be formed within 5\% of the axis length. An extracted value paired with a symbol is \textbf{accurate} if it lies within 1\% of the axis length on both axes, and \textbf{close} within 5\%. A symbol left without an extracted value is \textbf{missing}, and an extracted value that cannot be paired with a symbol is \textbf{made up}.}
\end{figure}

\paragraph{Curve matching.} We score the extracted data against the true symbols, the plotted data points whose exact positions we know, in two steps (Figure~\hyperref[fig:2]{2}). First, each extracted curve is matched to a true curve by its legend. In the rare case where no direct match is found (about 2\% of the curves in our experiments), a language model (Claude Opus 5.5) judges whether the label essentially means the same thing as one of the printed legend entries. This can happen, for example, when an extracted curve’s label gives only the composition from a legend that also lists the carrier concentration. By contrast, an extracted label Sn0.075 differs meaningfully from the legend entry Sn0.0075, and we consider the entire curve wrongly extracted. In this case, the symbols of the true curve count as \textbf{missing} (no corresponding extraction) and the values of the extracted curve as \textbf{made up} (no corresponding true curve). If two extracted curves carry the same label, neither is matched, because the label does not tell which one is correct.

\paragraph{Pairing and scoring.} Second, within each matched curve, the extracted values are paired one to one with the true symbols. At each step, the closest pair among the values and symbols not yet paired is taken (Figure~\hyperref[fig:2]{2}b). The distance between a value and a symbol is their deviation along $x$ or along $y$, whichever is larger, each as a share of the axis length. Pairs are allowed up to a deviation of 5\%.

Every plotted symbol then has one of three outcomes, whose shares add up to 100\%:

\begin{itemize}
  \item \textbf{Accurate:} the value-symbol pair deviates by at most 1\% of the axis length in both $x$ and $y$. This strict threshold is selected based on domain knowledge: on a $zT$ axis from 0 to 1 it is 0.01, and on a temperature axis from 300 to 800~K it is 5~K.
  \item \textbf{Close:} the value-symbol pair deviates by more than 1\% in $x$ or in $y$, but by at most 5\% in both. In the example above, 5\% is a shift of 0.05 in $zT$ or of 25~K in temperature, which is easily noticeable.
  \item \textbf{Missing:} no extracted value could be paired with the symbol.
\end{itemize}

Axis length is chosen here because it provides a stable measure of how accurately a point is placed on the figure, while a relative error depends heavily on the value itself and can become very large for values close to zero. However, a deviation of 1\% of the axis length does not always mean a small error in the extracted value, because that error also depends on the range of the axis. For example, on a logarithmic axis that spans several orders of magnitude, as in some resistivity plots, a deviation within 1\% can still change the extracted value by about 10\%. Nevertheless, we keep to the axis length because it provides a consistent measure of how well a model locates the symbols, and we consider 1\% a reasonable choice because it is strict in common cases.

On the side of the model extractions, an extracted value that is paired with no true symbol is counted as a \textbf{made-up} value. For example, it could be a second value for a symbol that already has one or a random point placed far from every curve. From these categories, we define the recall and precision of the extraction over all 50 test figures as follows. Recall is the share of the true symbols that are read accurately: how much of the data an extraction recovers. Precision is the share of the extracted values that are accurate: how far the extracted values can be trusted. While made-up values are not considered in recall, they lower the precision of the extraction.

\begin{equation*}
\text{Recall} = \frac{N_{\text{accurate}}}{N_{\text{accurate}} + N_{\text{close}} + N_{\text{missing}}}, \qquad \text{Precision} = \frac{N_{\text{accurate}}}{N_{\text{accurate}} + N_{\text{close}} + N_{\text{made up}}}
\end{equation*}

\FloatBarrier
\section{Results: plot extraction performance}\label{sec:3}

\subsection{Single request}\label{sec:3.1}

\begin{figure}[htbp]
\centering
\phantomsection\label{fig:3}
\includegraphics[width=1\textwidth]{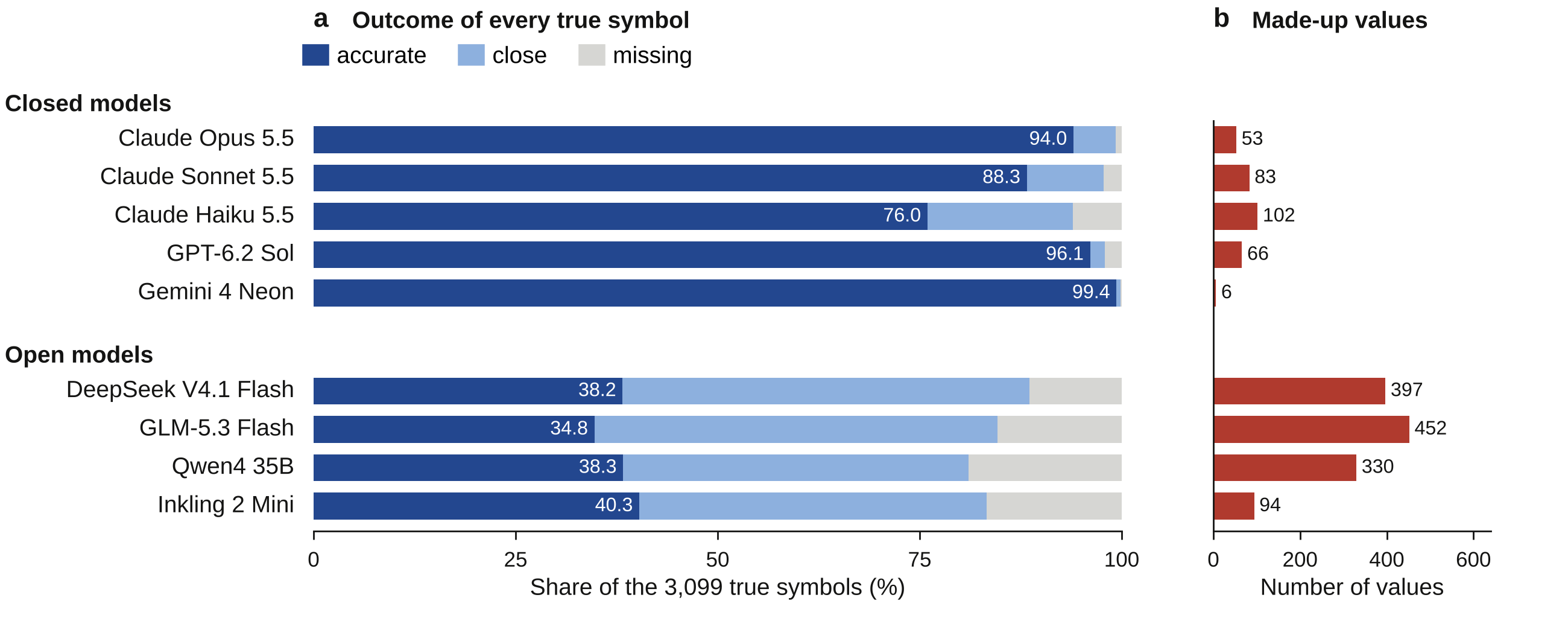}
\caption*{\textbf{Figure~3.} Each model's plot data extraction performance from a single request, on the 3,099 symbols of the 50 test figures. (a) The stacked bar gives the share of the symbols that are accurate (within 1\% of the axis length; the share is printed on the bar), close (found, but 1 to 5\% off) and missing. The three shares add up to 100\%. (b) The number of made-up values.}
\end{figure}

\paragraph{Overall accuracy.} Figure~\hyperref[fig:3]{3}a shows what each of the nine models reads from a single request. The stacked bar gives the outcome of every true symbol (accurate, close, or missing), and the red bar counts the made-up values. Surprisingly, when asked directly for the values, the strongest closed models read the plots by eye with high accuracy (99.4\% for Gemini 4 Neon, 96.1\% for GPT-6.2 Sol and 94.0\% for Claude Opus 5.5), even at the strict limit of 1\% of the axis length. Accuracy drops with the tier of the model: Claude Sonnet and Haiku read 88.3\% and 76.0\% of the symbols accurately, and the four open models only 35 to 40\%.

The main reason for the lower performance of the open models is not that they ignore or overlook the symbols. For 81 to 89\% of the plotted symbols, they extract a value within 5\%, but more than half of these values are not within 1\%, so that 43 to 50\% of all symbols are only close (light blue in Figure~\hyperref[fig:3]{3}a). Reading by eye, these open models place a value near its symbol but not on it. The more serious difference between open and closed models lies in the values that they make up (red in Figure~\hyperref[fig:3]{3}b). From a single request, three of the four open models make up 330 to 452 values each, more than one in ten of the values that they extract. The closed models make up only 6 to 102 values, at most 3.4\% of what they extract, and are therefore more trustworthy.

\begin{figure}[htbp]
\centering
\phantomsection\label{fig:4}
\includegraphics[width=1\textwidth]{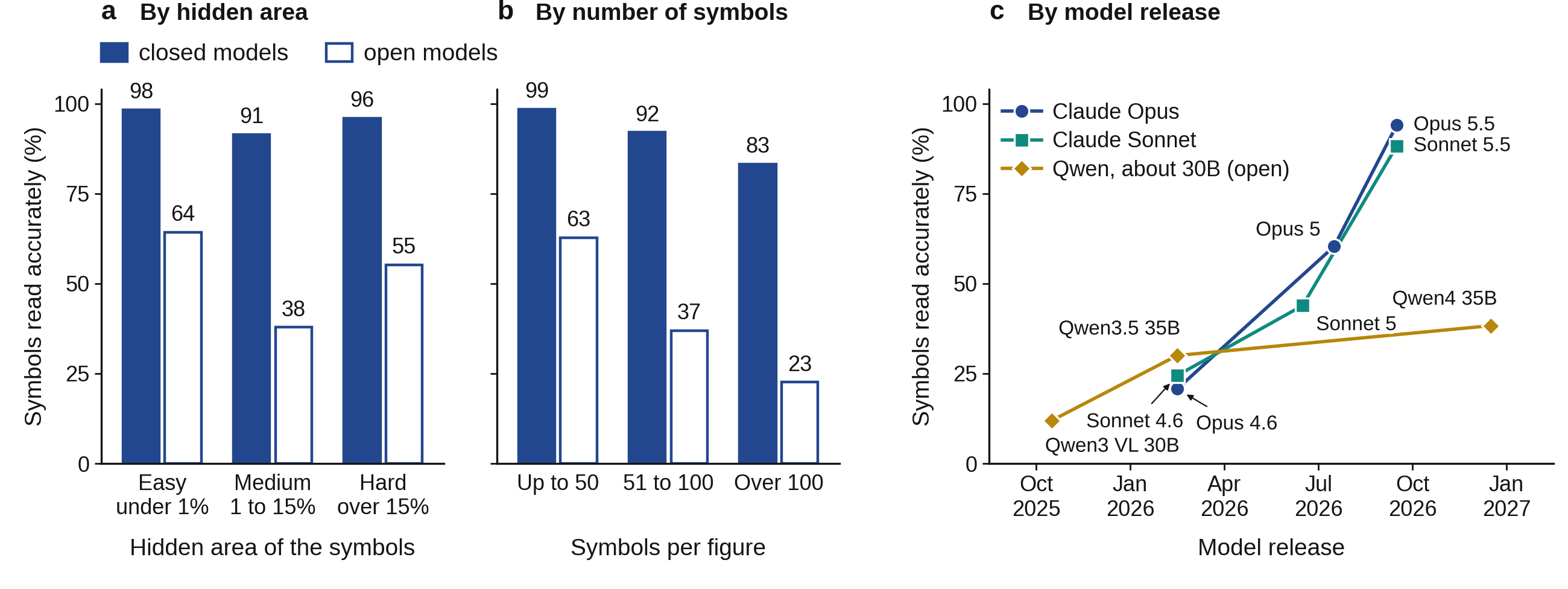}
\caption*{\textbf{Figure~4.} Accuracy from a single request, by test figure type and by model release. In (a) and (b), each bar is the average accuracy of the five closed models (filled) or the four open models (outlined) on the test figures of one group. (a) The figures grouped by the share of the symbol area that is hidden by other symbols (9, 26 and 15 figures). (b) The same figures grouped by their number of symbols (25, 18 and 7 figures). (c) How reading from a single request developed. Each point is the share of the 3,099 symbols that a model reads accurately, placed at the month since which its provider lists the model. Each model was run once, at the same reasoning setting as in the main test; Qwen3 VL 30B has no reasoning setting.}
\end{figure}

\paragraph{What makes a figure hard.} From the perspective of a human curator, we expected the figures in which symbols hide one another to be the hardest to read, but this is not what we find for these models. Sorted by the share of the symbol area that is hidden, the test figures show no noticeable trend from a single request (Figure~\hyperref[fig:4]{4}a). What matters instead is the number of symbols in a figure: on average, the closed models fall from 99\% accurate in the figures with up to 50 symbols to 83\% in the seven figures with more than 100 (Figure~\hyperref[fig:4]{4}b). This suggests that the length of the extraction task, rather than the difficulty of single symbols (overlap), is what limits a single request. This is particularly true for the open models, which fall from 63\% to 23\%. Another difficulty arises from the scale of the axes. Logarithmic axes are rare (five of the 50 figures) but much harder to read for all but the strongest models. The open models accurately read only 8 to 20\% of the symbols on them, and the lower-tier Claude Haiku 5.5 reads 39.5\%, against 85.0\% on linear axes. These five figures are also long (50 to over 200 symbols each), so part of this drop could come from their length.

\paragraph{Development timeline.} Because the high accuracy of the closed models surprised us, we checked whether this is a recent improvement in the models’ abilities and ran the predecessors of three of the models on the same 50 figures. Figure~\hyperref[fig:4]{4}c shows that reading a plot directly at this accuracy has become possible only within the past few months: in February 2026, none of the three model families read a third of the symbols accurately. Claude Opus 4.6, available since February 2026, reads only 20.7\% of the symbols accurately, Claude Opus 5 of July 60.3\%, and Claude Opus 5.5 of September 94.0\%. The Sonnet models follow the same pattern over the same months, and the small open Qwen models also improved, from 11.9\% in October 2025 to 38.3\% for Qwen4 35B.

\subsection{Expert rules}\label{sec:3.2}

The single request of Section~\ref{sec:3.1} gives the model only a general task. While many models already do well with it, a natural next question is whether the less capable ones do better when they are also told how a human expert reads a plot. To test this, we added five expert rules to the request in an attempt to better guide the model in data extraction: read the axes first, learn each symbol from the legend, go curve by curve against the nearest ticks, separate stacked symbols, and take the center of each symbol (Appendix~B.2). Table~\hyperref[tab:2]{2} shows no clear improvement overall, and the open models stay at 32 to 39\%. Each model also responds to the rules differently. The rules help GPT-6.2 Sol to cut its made-up values from 66 to 2, but the reverse happens for DeepSeek V4.1 Flash, whose made-up values rise from 397 to 579 and whose accurate share falls by 6 points. A likely explanation for the lack of clear improvement is that today's models already know how a scientific plot should be read, so writing the steps down adds little (unlike earlier model generations, for which prompt engineering was widely considered important). What the less capable models lack is therefore not additional guidance but the capability to take more precise measurements. While calibrating the axes from the tick marks and locating the center of each symbol in pixels are hard to carry out by eye, these processes can be delegated to code.

\begin{table}[htbp]
\centering
\phantomsection\label{tab:2}
\caption*{\textbf{Table~2.} Effect of the expert rules on a single request. Each cell gives the share of the 3,099 true symbols extracted accurately (within 1\% of the axis length), followed in brackets by the number of made-up values. The last column gives the change in the accurate share when the rules are added, in percentage points (calculated before rounding).}
\vspace{3pt}
\small\setlength{\tabcolsep}{5pt}
\begin{adjustbox}{max width=\textwidth}
\begin{tabular}{@{}lrrr@{}}
\toprule
Model & \makecell[br]{Single\\request} & \makecell[br]{Single request\\with expert rules} & \makecell[br]{Change\\(points)} \\
\midrule
\multicolumn{4}{@{}l}{\textit{Closed models}} \\
\quad Claude Opus 5.5 & 94.0\% (53) & 92.7\% (67) & $-$1.3 \\
\quad Claude Sonnet 5.5 & 88.3\% (83) & 89.6\% (52) & +1.3 \\
\quad Claude Haiku 5.5 & 76.0\% (102) & 73.2\% (135) & $-$2.7 \\
\quad GPT-6.2 Sol & 96.1\% (66) & 98.6\% (2) & +2.5 \\
\quad Gemini 4 Neon & 99.4\% (6) & 97.9\% (6) & $-$1.4 \\
\addlinespace
\multicolumn{4}{@{}l}{\textit{Open models}} \\
\quad DeepSeek V4.1 Flash & 38.2\% (397) & 31.8\% (579) & $-$6.4 \\
\quad GLM-5.3 Flash & 34.8\% (452) & 36.8\% (428) & +2.0 \\
\quad Qwen4 35B & 38.3\% (330) & 39.4\% (290) & +1.1 \\
\quad Inkling 2 Mini & 40.3\% (94) & 39.3\% (109) & $-$1.0 \\
\bottomrule
\end{tabular}
\end{adjustbox}
\end{table}

\subsection{Coding agents}\label{sec:3.3}

\begin{figure}[htbp]
\centering
\phantomsection\label{fig:5}
\includegraphics[width=1\textwidth]{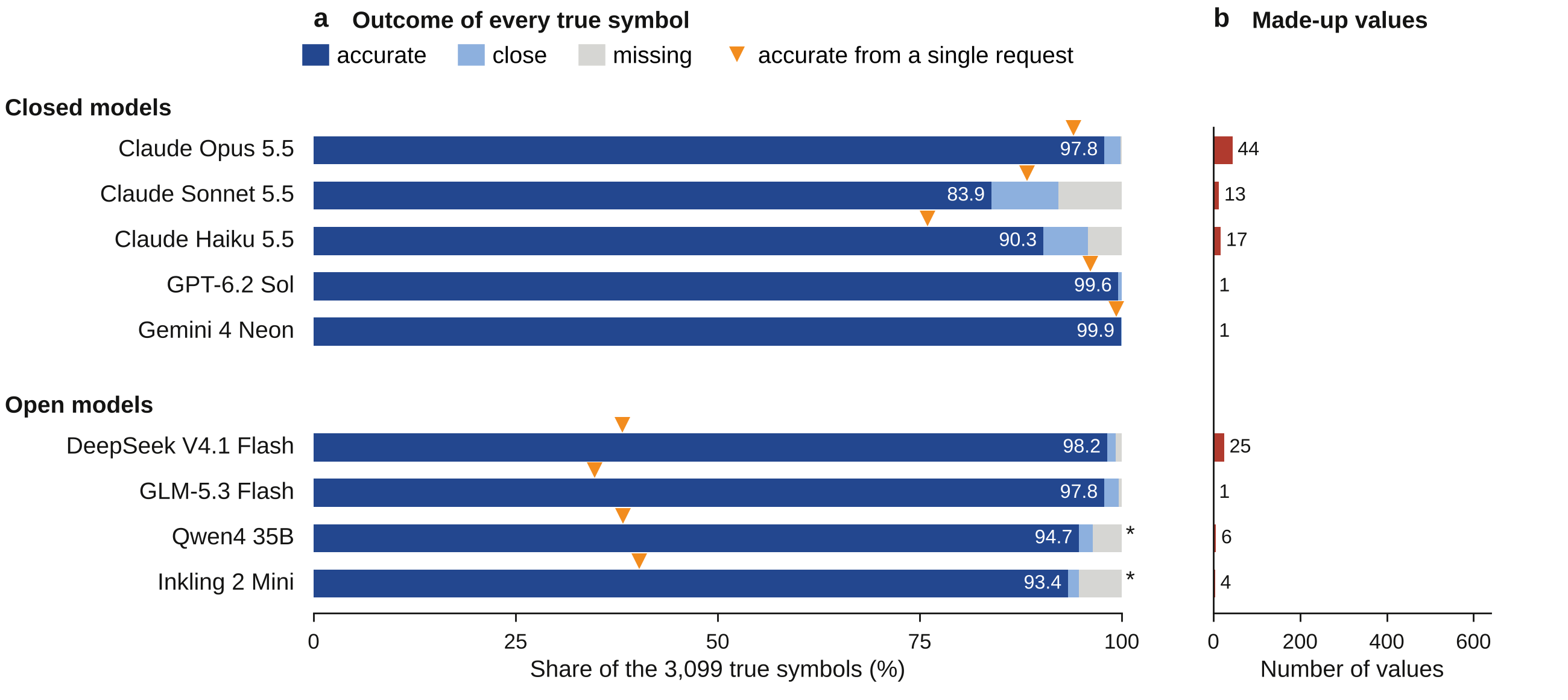}
\caption*{\textbf{Figure~5.} Each model's plot data extraction performance as a coding agent, on the 3,099 symbols of the 50 test figures. (a) The stacked bar gives the share of the symbols that are accurate (the share is printed on the bar), close and missing. The orange triangle above each bar marks the share that the same model extracted accurately from a single request. (b) The number of made-up values. *Runs that reached the time limit of 60 minutes count as no answer, and their symbols as missing (1 for Qwen4 35B and 3 for Inkling 2 Mini).}
\end{figure}

\paragraph{Overall accuracy.} The setup for a coding agent involves giving the model tools so that it can work in a loop, in which it runs code, looks at the result and tries again. In this work, we only provided each agent with the six basic tools mentioned in Section~\ref{sec:2.2}. With the newly added capability, all but one of the nine models extract more than 90\% of all symbols accurately, and the open models improve the most compared with the single request (triangles in Figure~\hyperref[fig:5]{5}a). All four open models rise from between 35 and 40\% of the symbols to over 90\%, which drastically narrows the gap to the closed models. Even the two small open models, Qwen4 35B and Inkling 2 Mini, reach 94.7\% and 93.4\%. A few runs of these two models (one of Qwen4 35B and three of Inkling 2 Mini) reached the limit of 60 minutes without an answer, which we consider too slow for practical data extraction. All symbols of those figures are consequently counted as missing, which lowers the recall of the two models. In the figures that they completed in time, they extract 97.6\% and 98.3\% of the symbols accurately.

\begin{figure}[htbp]
\centering
\phantomsection\label{fig:6}
\includegraphics[width=1\textwidth]{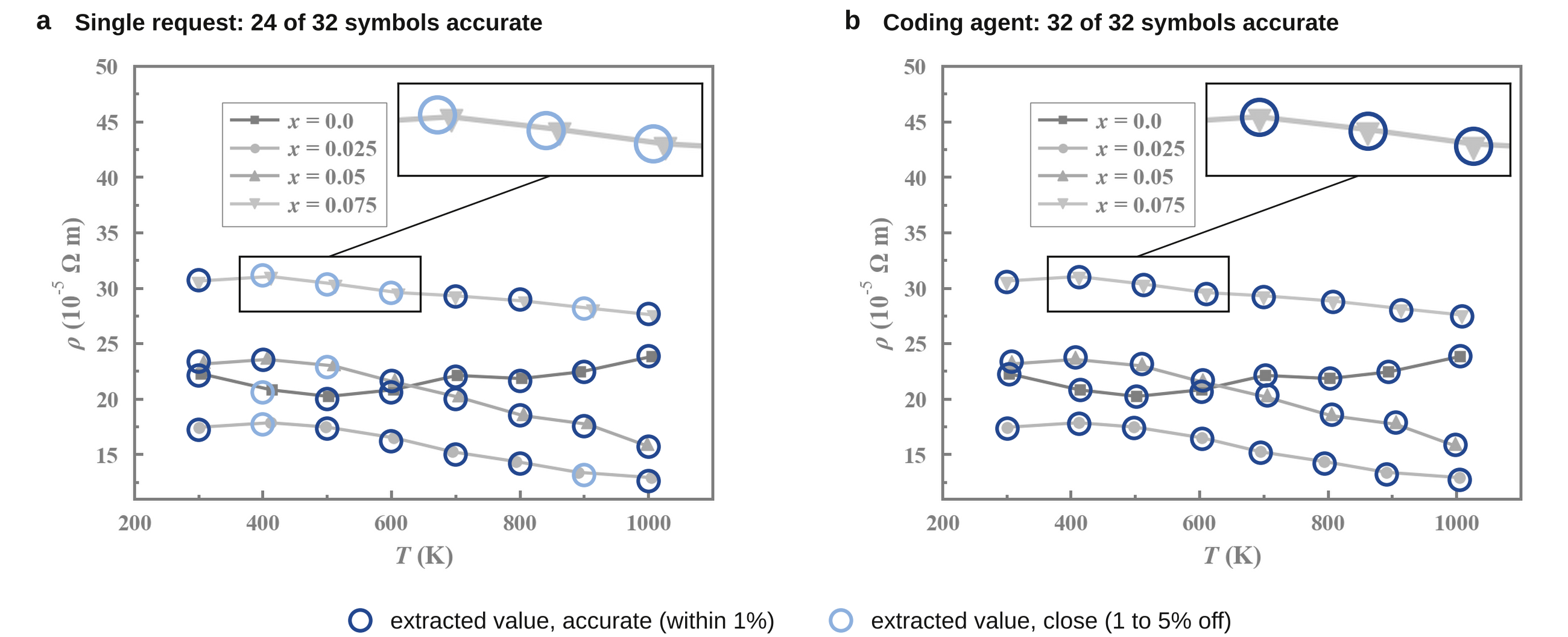}
\caption*{\textbf{Figure~6.} Test figure no. 11 read by a small open model, Qwen4 35B, (a) from a single request and (b) as a coding agent. The test figure is recolored to highlight the extraction results and the inset enlarges three symbols of the top curve.}
\end{figure}

The main gain in accuracy comes from the model no longer reading purely by eye, which is enough to find the symbols but not always enough to place them precisely. An example is shown in Figure~\hyperref[fig:6]{6}, where Qwen4 35B, from a single request, gives all 32 values of the figure at the round temperatures from 300 to 1,000~K (Figure~\hyperref[fig:6]{6}a), a reasonable guess based on the tick labels. As a coding agent, the same model locates the tick marks and the center of each symbol in pixels and converts these positions into values (Figure~\hyperref[fig:6]{6}b). Across the 50 test figures, the median error of the open models falls from about 1.1\% of the axis length by eye to about 0.2\% as coding agents (Table~E3). This accuracy does come at a higher cost and longer processing time, because an agent works over many steps (Table~E5 and Figure~E1). In our experiments, the open models take many more steps per figure than the closed models, which largely removes their pricing advantage unless they are run locally.

\paragraph{When the tools are not properly used.} One unusual behavior is observed for Claude Sonnet 5.5, the only model that gets worse when it can run code. While it makes up fewer values as a coding agent (13 against 83), it extracts only 83.9\% of the symbols accurately, against 88.3\% from a single request, and falls even below the two small open models. To understand this behavior, we examined its run logs and found that although the agent may write and run Python, Claude Sonnet 5.5 never loaded the image into its code, which it would need in order to enlarge a region or to locate the tick marks and the symbols in pixels. Essentially, it looked at each figure once, read the values by eye and saved them. This indicates that simply providing the tools is not enough to improve the extraction accuracy, and what matters is whether the model uses them. To test this, we repeated the extraction with the reasoning setting of Claude Sonnet 5.5 raised from medium to high. It then loaded the image into its code in 13 of the 50 figures, in which it extracts 96.2\% of the symbols accurately, against 63.4\% at medium. This contrast in the model’s performance when the tools are properly used suggests that a stricter task, which requires the agent to measure the image with its code, would be beneficial. Examining the agent's run log is equally important, as it provides evidence of how the agent interacted with each figure, so that figures read only by eye can be consistently flagged for further confirmation.

\paragraph{Symbol ambiguity.} Another issue we encountered is harder to notice because it does not directly show in the performance metrics. On one of the resistivity plots, we noticed that while all agents accurately extracted every symbol of a curve drawn with upward triangles, the values extracted by eight of them are consistently too high, for five of them by more than 10\%. Part of the reason is the long logarithmic axis, on which even a deviation of less than 1\% of the axis length can result in a large error in the value (Section~\ref{sec:2.3}). The other part lies in the triangle itself. The five agents with the largest shift appear to have taken the middle of its height as the location of the data, which is the default in Matplotlib. In our test figures, however, we placed the data at the center of mass, which is the default in plotting software such as Origin. Unlike in circles or squares, the center of mass of an upward triangle lies below the middle of its height, so these agents read every value too high. This ambiguity in the plotting convention can therefore be an issue for extracting data from triangle symbols, especially when no connecting line gives the agent a further hint, as is the case here. In the test figures with such connecting lines, all nine agents typically place the triangles closer to the true position.

\FloatBarrier
\section{Provenance}\label{sec:4}

\subsection{The PixTrace provenance protocol for thermoelectric extraction}\label{sec:4.1}

Most of the coding agents shown in Section~\ref{sec:3.3} already extract plot data with high accuracy, but even the best still miss symbols, place symbols inaccurately or make up values (Figure~\hyperref[fig:5]{5}). A plain answer also does not show how each value was obtained, so the research community can neither tell which values to trust nor conduct downstream screening by any criterion. Therefore, reliable large-scale extraction necessitates a record of provenance that shows where each value comes from and can be readily checked later by a person or a program. Such a record may also help the agent itself, which can check its own work during extraction. Here, in addition to showing that accurate, large-scale extraction of thermoelectric plot data is now within reach, we propose PixTrace, a provenance protocol in which the agent writes, alongside its answer, a record of where each value comes from in the image. PixTrace comes in three parts: a tick check, an evidence check and a round-trip check (Appendix~B.4).

\begin{figure}[htbp]
\centering
\phantomsection\label{fig:7}
\includegraphics[width=1\textwidth]{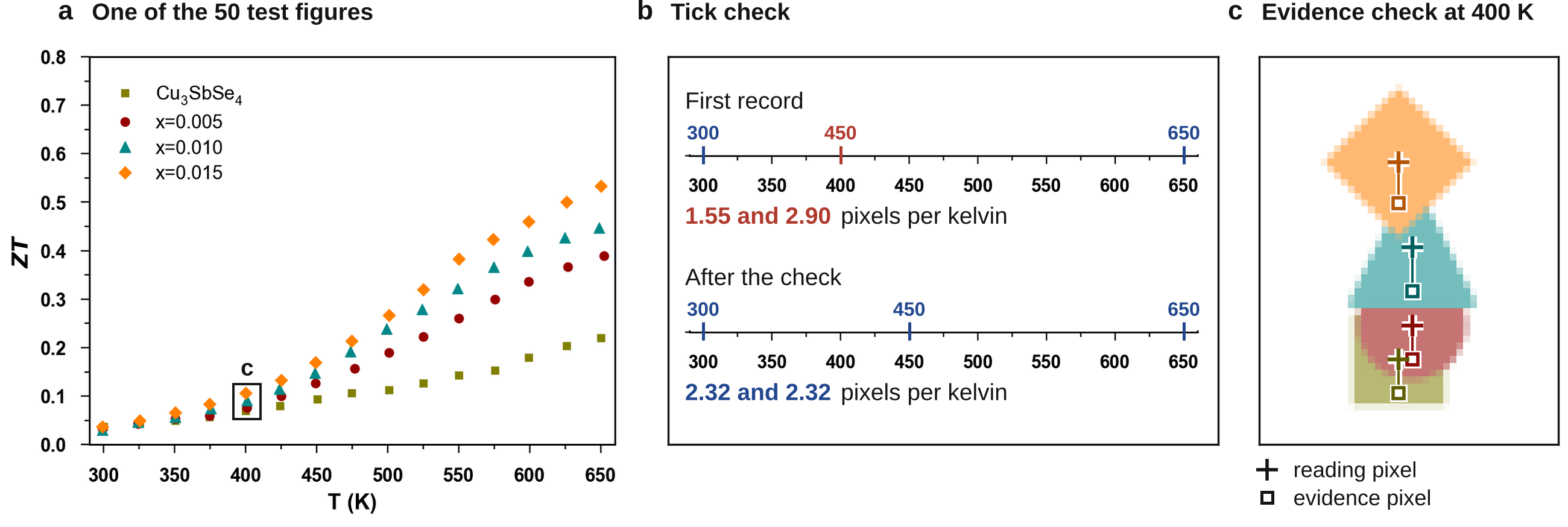}
\caption*{\textbf{Figure~7.} The provenance record of Claude Opus 5.5. (a) The test figure, with a box around the part enlarged in (c). (b) The ``tick check''. The agent first recorded the tick 450 at the pixel of the tick mark 400, which it then corrected itself. (c) The ``evidence check''. Each extracted value has its reading pixel, and the evidence pixels are correctly placed on visible parts of the respective symbols.}
\end{figure}

\paragraph{Tick check.} For each axis, the agent records at least two labeled tick marks with their printed values and their pixels, which calibrate the axis. A tool draws these ticks on the image and calculates the spacing between them, so that a tick recorded on the wrong mark shows as an uneven spacing (Figure~\hyperref[fig:7]{7}b).

\paragraph{Evidence check.} For each value, the agent is asked to record the pixel from which the value was read (reading pixel) and one to three evidence pixels that support the extraction. The agent is instructed to take the evidence pixels from a visible part of the symbol it is extracting. Within a curve, a reading pixel can only appear once, and in the whole figure, an evidence pixel can only appear once. A tool then draws the reading pixel and the evidence pixels of every extracted value on the image (Figure~\hyperref[fig:7]{7}c) and reports any pixel that breaks one of these two rules.

\paragraph{Round-trip check.} The recorded ticks (axis calibration) are also used to convert each reading pixel back into a value, which should match the value that the agent extracted. If the two differ by more than 1\% of the axis length in $x$ or $y$, the extracted value is flagged for review.

The tick and evidence records make each extracted value systematically checkable. For example, a program can flag any axis whose recorded ticks are unevenly spaced, resulting in an inconsistent pixel-to-unit conversion ratio (Figure~\hyperref[fig:7]{7}b). The round-trip check can also show that a value and its record do not agree, which points to an inconsistency in the agent’s work. The PixTrace records can be used to develop further checks. For example, a program could check whether the evidence pixels of a curve all have the same color as the curve's symbol in the legend, which would show whether the agent worked on the right curve. It could also check that no reading or evidence pixel lies on empty space, although hollow symbols would have to be treated with caution. While these checks do not strictly show whether each reading pixel sits at the exact center of its symbol, a later, more capable model could judge this from the records instead of extracting everything again.

Finally, while one can ask the agent to outline the entire symbol behind each extracted value for provenance control, such an outline would often have to include parts of the symbol that are hidden under other symbols. Compared to PixTrace, which only asks for pixels on visible parts of the symbol, an outline would be harder to check systematically, because hidden parts cannot be compared with anything on the image.

\subsection{Accuracy under the protocol}\label{sec:4.2}

Because keeping provenance records is extra work for the agents, we further investigated whether it reduces their accuracy. Here, we report the results of four coding agents, each run once on each figure with the expert rules and the two provenance tools. The results in Table~\hyperref[tab:3]{3} show that the additional provenance task did not undermine the models' performance and, if anything, made them more careful. This also holds for the two open models, including the small Qwen4 35B, for which the added task was expected to be a burden. With the records, the four models extract between 96.7\% and 99.9\% of the symbols accurately, so the gap between open and closed models remains small. The clearest improvement is in the made-up values (extracted values that cannot be paired with any symbol), which almost disappear for three of the models. This is important for data quality control in materials informatics. The number of made-up values rose slightly for Qwen4 35B, because it dropped one letter from the names of two curves (``PMTDPAQ'' for the printed ``PMTDPABQ''), so that its 11 otherwise accurate values on them count as made up. The round-trip check also flags 151 of the 3,056 values of Qwen4 35B. A closer look shows that most of them (138) result from the agent pairing correctly extracted values with the wrong reading pixels. Therefore, the issue flagged by the round-trip check lies mainly in how Qwen4 35B organized its provenance records, and not in the quality of the extracted values.

\begin{table}[htbp]
\centering
\phantomsection\label{tab:3}
\caption*{\textbf{Table~3.} The performance of coding agents with and without running the PixTrace protocol on the 50 test figures, one run per figure. For each setting, the columns give the shares of the 3,099 true symbols, in \%, that were extracted accurately (within 1\% of the axis length), close (found, but 1 to 5\% off) and missing, and the number of made-up values. The three shares add up to 100\% before rounding. “Flagged” is the number of extracted values that do not match their provenance record in the round-trip check.}
\vspace{3pt}
\footnotesize\setlength{\tabcolsep}{4pt}
\begin{lrbox}{\tablebox}
\begin{adjustbox}{max width=\textwidth}
\begin{tabular}{@{}lrrrrrrrrr@{}}
\toprule
 & \multicolumn{4}{c}{Plain coding agent} & \multicolumn{5}{c}{PixTrace protocol} \\
\cmidrule(lr){2-5}\cmidrule(lr){6-10}
Model & Accurate & Close & Missing & Made up & Accurate & Close & Missing & Made up & Flagged \\
\midrule
\multicolumn{10}{@{}l}{\textit{Closed models}} \\
\quad Claude Opus 5.5 & 97.8 & 2.0 & 0.2 & 44 & 98.3 & 1.3 & 0.4 & 0 & 0 \\
\quad GPT-6.2 Sol & 99.6 & 0.4 & 0.0 & 1 & 99.9 & 0.1 & <0.1 & 0 & 0 \\
\addlinespace
\multicolumn{10}{@{}l}{\textit{Open models}} \\
\quad DeepSeek V4.1 Flash & 98.2 & 1.0 & 0.8 & 25\rlap{*} & 97.9 & 1.5 & 0.7 & 1 & 0 \\
\quad Qwen4 35B & 94.7 & 1.7 & 3.6\rlap{\textsuperscript{\dag}} & 6 & 96.7 & 1.5 & 1.8 & 12\rlap{\textsuperscript{\ddag}} & 151 \\
\bottomrule
\end{tabular}
\end{adjustbox}
\end{lrbox}
\usebox{\tablebox}\par\vspace{3pt}
\parbox{\wd\tablebox}{\footnotesize\raggedright
*\,Of these, 20 are accurate values on two curves whose composition was misread (``Zr0.7Ni0.7Sn0.6'' for the printed ``Zr9Ni7Sn8'').\par\textsuperscript{\dag}\,Includes one figure on which the run reached the 60-minute limit and gave no answer.\par\textsuperscript{\ddag}\,Of these, 11 are accurate values on two curves whose names were written with one letter missing.}
\end{table}

\FloatBarrier
\section{Test on unpublished figures}\label{sec:5}

Although the 50 test figures hold real experimental data and were redrawn to closely resemble their published originals, they are nevertheless synthetic images. As a final test, we took real experimental data from an unpublished study of GeTe--AgBiTe\textsubscript{2} alloys by one of our coauthors, whom we asked to plot it as for submission to a journal, without benchmarking in mind. Because the study is unpublished, no model can have seen these panels in training, and their values are in no published database such as Starrydata. The test contains six panels, showing the Seebeck coefficient, the electrical conductivity, the power factor, the thermal conductivity, the weighted mobility and $zT$ of eight compositions against temperature, with 480 symbols in all (shown in Appendix~I). The four models from Section~\ref{sec:4} read each panel once in each of three settings: from a single request, as a plain coding agent and under the PixTrace protocol, and the results are given in Table~\hyperref[tab:4]{4}.

\begin{table}[p]
\centering
\phantomsection\label{tab:4}
\caption*{\textbf{Table~4.} The six unpublished panels (480 symbols) extracted by the four models of Section~\ref{sec:4} in three settings, one run per panel. For each setting, the columns give the shares of the symbols, in \%, that were extracted accurately (within 1\% of the axis length), close (found, but 1 to 5\% off) and missing, and the number of made-up values. The three shares add up to 100\% before rounding. “Flagged” is the number of extracted values that fail the round-trip check, which needs a PixTrace record.}
\vspace{3pt}
\small\setlength{\tabcolsep}{5pt}
\begin{lrbox}{\tablebox}
\begin{adjustbox}{max width=\textwidth}
\begin{tabular}{@{}llrrrrr@{\hspace{0.6em}}}
\toprule
Model & Setting & Accurate & Close & Missing & Made up & Flagged \\
\midrule
Claude Opus 5.5 & Single request & 98.8 & 1.3 & 0.0 & 0 & -- \\
 & Plain coding agent & 98.3 & 1.7 & 0.0 & 0 & -- \\
 & PixTrace protocol & 98.5 & 1.3 & 0.2 & 0 & 0 \\
\addlinespace
GPT-6.2 Sol & Single request & 100.0 & 0.0 & 0.0 & 0 & -- \\
 & Plain coding agent & 100.0 & 0.0 & 0.0 & 0 & -- \\
 & PixTrace protocol & 100.0 & 0.0 & 0.0 & 0 & 0 \\
\addlinespace
DeepSeek V4.1 Flash & Single request & 79.2 & 20.0 & 0.8 & 0 & -- \\
 & Plain coding agent & 99.8 & 0.2 & 0.0 & 0 & -- \\
 & PixTrace protocol & 94.2 & 0.2 & 5.6 & 17\rlap{*} & 1\rlap{\textsuperscript{\dag}} \\
\addlinespace
Qwen4 35B & Single request & 87.3 & 12.5 & 0.2 & 1 & -- \\
 & Plain coding agent & 95.6 & 4.4 & 0.0 & 0 & -- \\
 & PixTrace protocol & 92.1 & 6.9 & 1.0 & 0 & 0 \\
\bottomrule
\end{tabular}
\end{adjustbox}
\end{lrbox}
\usebox{\tablebox}\par\vspace{3pt}
\parbox{\wd\tablebox}{\footnotesize\raggedright
*\,These 17 values are accurate but lie on two curves whose composition DeepSeek V4.1 Flash misread, so they count as made up.\par\textsuperscript{\dag}\,DeepSeek V4.1 Flash wrote 300~K for this value, although its own reading pixel lies at 305.6~K, which is correct.}
\end{table}

\begin{figure}[p]
\centering
\phantomsection\label{fig:8}
\includegraphics[width=0.87\textwidth]{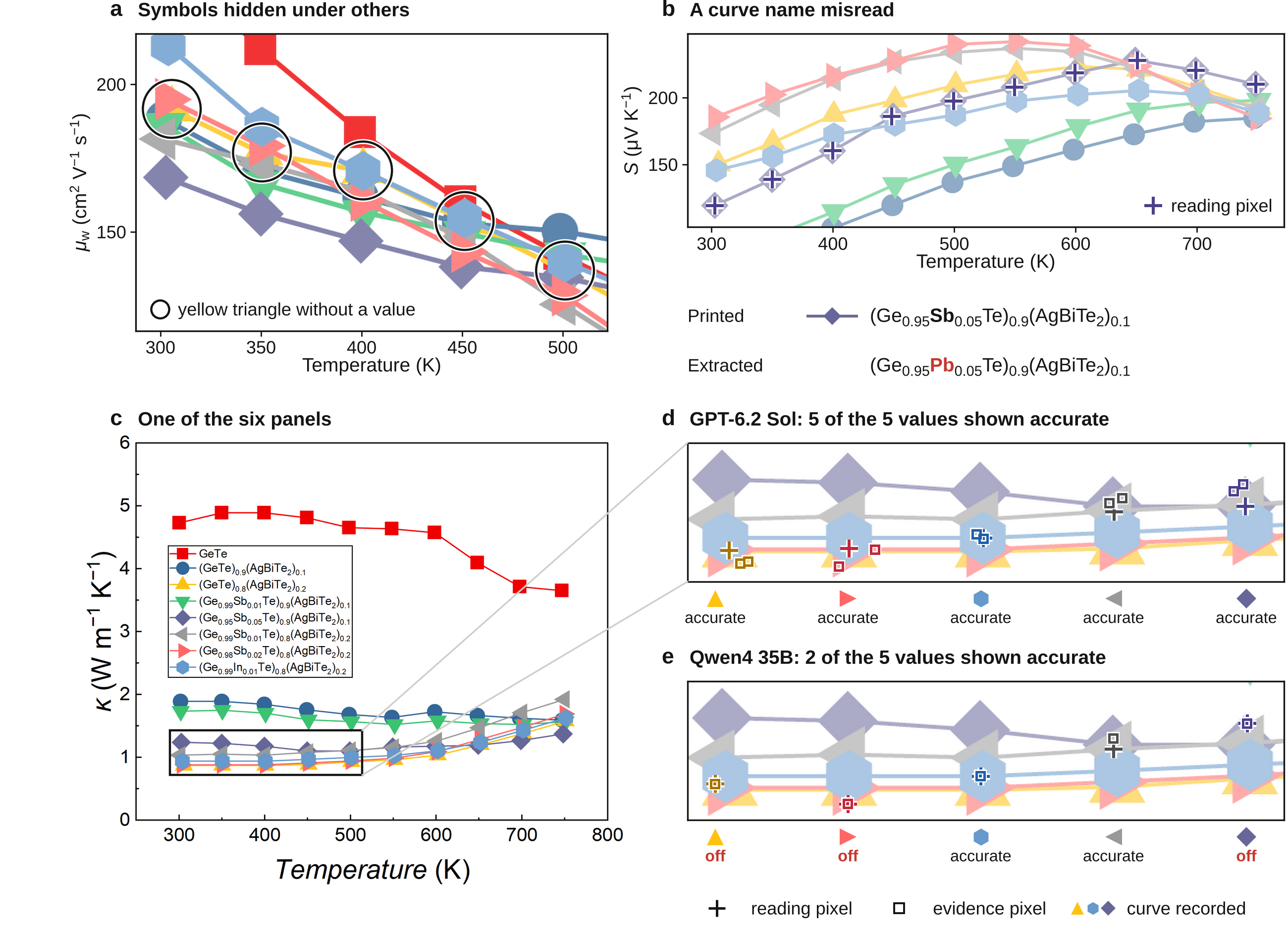}
\caption*{\textbf{Figure~8.} Three of the six unpublished panels under the PixTrace protocol. (a) Part of the weighted mobility panel. The circles mark the true centers of five symbols of one curve (yellow triangles) that lie almost entirely under other symbols, and for which DeepSeek V4.1 Flash and Qwen4 35B gave no value. (b) Part of the Seebeck coefficient panel, with the reading pixels (+) that DeepSeek V4.1 Flash recorded for one curve. Its ten values are accurate, but it wrote Pb for the printed Sb in the name of the curve. (c) The panel of the thermal conductivity, with the part enlarged in (d) and (e). Provenance records of (d) GPT-6.2 Sol and (e) Qwen4 35B on that part. For readability, each temperature column shows the record of one curve only, whose symbol is drawn below the column and marked as accurate or as off.}
\end{figure}

Compared with the 50 test figures, a single request did better on these six panels for all four models, and much better for the open models (79.2\% and 87.3\% of the symbols accurate, against 38.2\% and 38.3\%). The likely reason is that the six panels are easier to read by eye. They are well-plotted in distinct colors, and every curve is measured at ten temperatures about 50~K apart. As plain coding agents, the four models read the six panels as well as the 50 test figures, and extract 95.6 to 100\% of the symbols accurately, with no missing or made-up values. Under the PixTrace protocol, the two open models lost some accuracy (Table~\hyperref[tab:4]{4}), and one shared reason is that they stopped extracting values for symbols that are heavily stacked (Figure~\hyperref[fig:8]{8}a). We attribute this partly to our expert rules, which say that a symbol that cannot be seen at all should not be extracted to avoid making up values. The more notable issue arises in DeepSeek V4.1 Flash, which misread the legend of two curves, so that its 17 values on them, although accurate, count as made up and the 20 symbols of these curves as missing (Figure~\hyperref[fig:8]{8}b). While the focus of this work is on benchmarking plot extraction in thermoelectric literature, these cases show that close attention also needs to be paid to legend identification and extraction, because one misread sample name or composition essentially renders a data record unusable.

The value of the PixTrace record is shown in Figure~\hyperref[fig:8]{8}c to e, where each extracted value comes with its reading pixel and its evidence pixels. GPT-6.2 Sol correctly reads the centers of symbols that lie under others and puts its evidence on the visible parts. For the three values of Qwen4 35B that are off, the record sheds some light on what went wrong. For these heavily overlapping symbols, the model likely did not consider the full shape of the symbol and took its visible part for its center, as is the case for the pink triangle and the purple diamond. For the yellow triangle, Qwen4 35B wrongly placed its evidence pixel on the symbol of another curve. This ability to trace how a model arrived at a value matters in a real extraction, because it makes it easier to judge whether the value can be trusted.

\FloatBarrier
\section{Toward a comprehensive database of experimental thermoelectric data}\label{sec:6}

Taken together, these results show that the autonomous extraction of thermoelectric plot data is now within reach, using both open and closed models. From our experiments, extraction is most accurate when a model runs as a coding agent, and our PixTrace protocol makes the extractions checkable, because each value comes with a provenance record. Extraction at the highest quality is also cheap, even without running open models on one's own hardware. As coding agents, the three closed models that extract at least 97\% of the symbols accurately cost 9 to 62 US cents per figure (Table~E5). At half a minute to five minutes per figure, five runs in parallel would read 10,000 figures in under a day to about a week.

\begin{figure}[!htb]
\centering
\phantomsection\label{fig:9}
\includegraphics[width=1\textwidth]{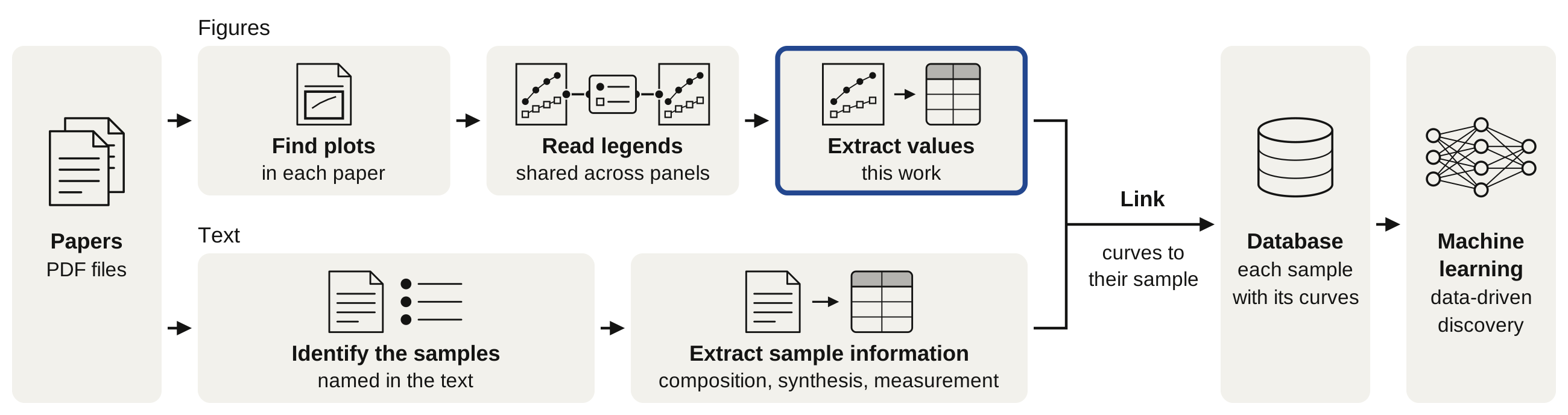}
\caption*{\textbf{Figure~9.} The steps from papers to a database of experimental thermoelectric data. On the figure side, the plots are found in each paper, the legends shared across panels are read and the values are extracted (this work). On the text side, the samples are identified and their composition, synthesis and measurement conditions are extracted. Linking the curves to their sample gives a comprehensive thermoelectric database for machine learning.}
\end{figure}

Extracted at this scale, plot data, the largest untapped store of experimental thermoelectric data, could feed machine learning at a scale that hand curation cannot reach. However, reading figures is only one step, and the values alone are of limited use. To build a comprehensive database on the scale of the Materials Project\cite{Jain2013} for thermoelectric experimentalists, each curve must also be correctly linked to its sample, that is, to the composition, synthesis and measurement conditions given in the text of the paper. This requires combining several workflows on the figure side and on the text side (Figure~\hyperref[fig:9]{9}). On the figure side, the target plots must first be identified in each paper and their legends understood across panels before the values can be extracted. On the text side, each unique sample must be identified and its information extracted, so that the two sides can be joined into a database for machine learning. Nevertheless, extracting plot data by hand has long been a bottleneck of data curation. With autonomous extraction now within reach, we expect databases and machine learning for thermoelectrics to greatly advance.

\FloatBarrier
\section{Conclusions}\label{sec:7}

We show for the first time that language models can extract thermoelectric plot data on their own with high accuracy. Even when asked directly for the values, state-of-the-art closed models extract them accurately, far ahead of open models, which find most of the symbols but often place them only roughly. This gap largely disappears once the models work as coding agents and measure the image with code. In our experiments, the best closed and open models read nearly all of the 3,099 symbols in 50 literature-style figures accurately, with few made-up values. This performance carries over to a held-out set of six unpublished figures. Additionally, our proposed PixTrace protocol makes autonomous extraction checkable by asking the agent to record the provenance of its axis calibration and of every extracted value. Finally, with accurate, checkable, autonomous plot extraction at large scale now within reach, we take one step closer to a comprehensive database of experimental thermoelectric data that can accelerate the design of thermoelectric materials.

\end{document}